\documentclass[aps,prl,reprint,superscriptaddress]{revtex4-2}
\usepackage{longtable}
\usepackage{graphicx}
\begin{document}

% Use the \preprint command to place your local institutional report
% number in the upper righthand corner of the title page in preprint mode.
% Multiple \preprint commands are allowed.
% Use the 'preprintnumbers' class option to override journal defaults
% to display numbers if necessary
%\preprint{}

%Title of paper
\title{A new spectral feature in Neutral Fe K-Shell Emission from the Galactic Center Resolved by XRISM}

% repeat the \author .. \affiliation  etc. as needed
% \email, \thanks, \homepage, \altaffiliation all apply to the current
% author. Explanatory text should go in the []'s, actual e-mail
% address or url should go in the {}'s for \email and \homepage.
% Please use the appropriate macro foreach each type of information

% \affiliation command applies to all authors since the last
% \affiliation command. The \affiliation command should follow the
% other information
% \affiliation can be followed by \email, \homepage, \thanks as well.
\author{Marc Audard}
\affiliation{Department of Astronomy, University of Geneva, Versoix CH-1290, Switzerland}

\author{Hisamitsu Awaki}
\affiliation{Department of Physics, Ehime University, Ehime 790-8577, Japan}

\author{Ralf Ballhausen}
\affiliation{Department of Astronomy, University of Maryland, College Park, MD 20742, USA}
\affiliation{NASA / Goddard Space Flight Center, Greenbelt, MD 20771, USA}
\affiliation{Center for Research and Exploration in Space Science and Technology, NASA / GSFC (CRESST II), Greenbelt, MD 20771, USA}

\author{Aya Bamba}
\affiliation{Department of Physics, University of Tokyo, Tokyo 113-0033, Japan}

\author{Ehud Behar}
\affiliation{Department of Physics, Technion, Technion City, Haifa 3200003, Israel}

\author{Rozenn Boissay-Malaquin}
\affiliation{NASA / Goddard Space Flight Center, Greenbelt, MD 20771, USA}
\affiliation{Center for Research and Exploration in Space Science and Technology, NASA / GSFC (CRESST II), Greenbelt, MD 20771, USA}
\affiliation{Center for Space Sciences and Technology, University of Maryland, Baltimore County (UMBC), Baltimore, MD 21250, USA}

\author{Laura Brenneman}
\affiliation{Center for Astrophysics | Harvard-Smithsonian, Cambridge, MA 02138, USA}

\author{Gregory V. Brown}
\affiliation{Lawrence Livermore National Laboratory, Livermore, CA 94550, USA}

\author{Lia Corrales}
\affiliation{Department of Astronomy, University of Michigan, Ann Arbor, MI 48109, USA}

\author{Elisa Costantini}
\affiliation{SRON Netherlands Institute for Space Research, Leiden, The Netherlands}

% ...

\collaboration{XRISM Collaboration}\noaffiliation
\date{\today}

\begin{abstract}
%The physical and chemical states of interstellar iron remain poorly understood. Using the Resolve instrument onboard the XRISM satellite, we detected an unidentified emission-line feature on the high-energy side of the neutral iron K$\alpha$ line emitted from molecular gas at the galactic center.  None of the conventionally suspected  origins  provides a satisfactory explanation,  likely due to insufficient existing laboratory data for various states of heavy elements, including iron.  Identifying its origin will provide new insights into condensed matter physics, as well as  the state of interstellar iron.
We report the 3.2$\sigma$ detection of an unidentified emission-line feature at $\sim6425$~eV on the high-energy side of the neutral iron K$\alpha$ line emitted from a molecular cloud in the Galactic Center, using the Resolve instrument onboard the XRISM satellite. No known lines can account for the feature, suggesting the possibility of an unexpectedly large variation in line profiles, possibly the Fe K-shell satellite lines, depending on the physical and chemical conditions of the matter. Revealing its origin will provide new insights into atomic and condensed-matter physics and interstellar physics.
\end{abstract}

% insert suggested keywords - APS authors don't need to do this
%\keywords{}

%\maketitle must follow title, authors, abstract, and keywords
\maketitle

% body of paper here - Use proper section commands
% References should be done using the \cite, \ref, and \label commands
\paragraph{Introduction.---}
% Put \label in argument of \section for cross-referencing
%\section{\label{}}
Understanding the physical and chemical state of  iron in the interstellar medium is key to tracing how heavy elements produced in stars cycle through interstellar space, assemble into interstellar molecular clouds (MCs) and  are eventually incorporated into subsequent generations of stars and planets.   Observations indicate  the depletion of heavy elements in the gaseous interstellar medium,  suggesting that most interstellar  iron is incorporated into dust grains \citep{Jenkins04}. Yet, its chemical forms and ionization states remain uncertain.

The central region of the Milky Way, the Galactic Center region (GCR), provides a unique laboratory for probing interstellar matter through X-ray elemental analysis. K-shell line emission  from neutral iron atoms (K$\alpha$ at 6.4~keV and K$\beta$ at 7.0~keV; hereafter collectively referred to  as ``neutral Fe lines'') in the GCR was discovered by the X-ray astronomy satellite ASCA \cite{Tanaka94}. Its X-ray CCDs had sufficient energy resolution  ($\sim130$~eV at 5.9~keV) to distinguish neutral Fe K$\alpha$ emission from the lines of highly ionized  iron (at 6.7~keV and 6.97~keV for Fe XXV He$\alpha$ and  Fe XXVI Ly$\alpha$, respectively; cf.\cite{Koyama96}). The neutral Fe emission is spatially correlated with giant MCs, indicating that the  MCs are irradiated by X-rays from external sources or by low-energy cosmic rays. This system thus constitutes a natural experimental setup for X-ray elemental analysis of MCs.  Multiple detections of line-intensity variability on timescales of $\lesssim10$ yr support photoionization caused by X-ray irradiation \citep{Koyama08, Inui09, Zhang15}, as only this mechanism can explain such rapid changes across MCs of order 10 light years in size. The observed line fluxes require an illuminating X-ray source with a luminosity of $\sim10^{39}$ erg s$^{-1}$,  rendering the supermassive black hole Sagittarius (Sgr) A$^*$ the most plausible candidate for the irradiating source \cite{Ponti10, Nobukawa11}. MCs emitting the neutral Fe lines through X-ray photoionization are called X-ray reflection nebulae. Resolving the detailed spectral structure of the neutral Fe lines  has the potential to enable us to constrain the chemical forms and ionization states of the emitting  iron in MCs, but  conventional X-ray CCD spectroscopy lacks the required spectral resolution.

The XRISM satellite \citep{Tashiro2025}, launched in 2023, is equipped with Resolve \citep{Ishisaki2022, Porter2025}, which comprises the X-ray Mirror Assembly and  an X-ray microcalorimeter. Resolve has the capability to probe the detailed Fe K-shell spectral structure described above, with an energy resolution of $\sim4.5$~eV (FWHM) at 5.9~keV, which is over 25 times higher than that of X-ray CCDs. In this paper, we present an exploratory study of an MC in the GCR with Resolve and report the detection of a previously unidentified feature in its neutral Fe lines that cannot be explained by laboratory spectra of metallic  iron. 
Quoted statistical uncertainties in the text are at the 90\% confidence level, and error bars in figures denote $1\sigma$ uncertainties.

\paragraph{Analysis and Results.---}
XRISM/Resolve observations of an MC in the GCR were conducted in February and August 2024. The observed region  encompasses the X-ray reflection nebula ``Bridge'', which was discovered  by Ponti et al. \cite{Ponti10} with XMM-Newton.   The $3' \times 3'$ fields of view  of the two Resolve observations were almost identical and  located $9'$ east of Sgr A$^*$, where observations had found the  strongest neutral Fe-line intensity  in the GCR in recent years.
The obtained spectra   were Doppler-shifted in opposite directions  due to the Earth's orbital motion. We corrected the energy scale of each spectrum to the solar-system barycentric frame. 
After the correction, the two spectra were very similar and were therefore combined for analysis to  maximize counting statistics, except where otherwise noted.
We conducted spectral fitting in the 5--8~keV band,  using  chi-squared ($\chi^2$) statistics and C~statistics \citep{Cash79}. 
Further details of the observations, calibration, and data reduction are described in the Supplemental Material \cite{Supplement}. 
%The errors of count rate per original bin are subject to Poisson statistics, but spectral binning can allow for approximation by the Gaussian distribution. Thus, 

In the Resolve X-ray spectrum, we detected the prominent Fe K$\alpha$ (K$\alpha_1$ and K$\alpha_2$) and K$\beta$-line complexes from neutral iron. Figures 1(a) and
1(b) display the obtained spectra for the energy bands encompassing the respective lines.

\begin{figure}[t]
\begin{center}
\includegraphics[width=70mm]{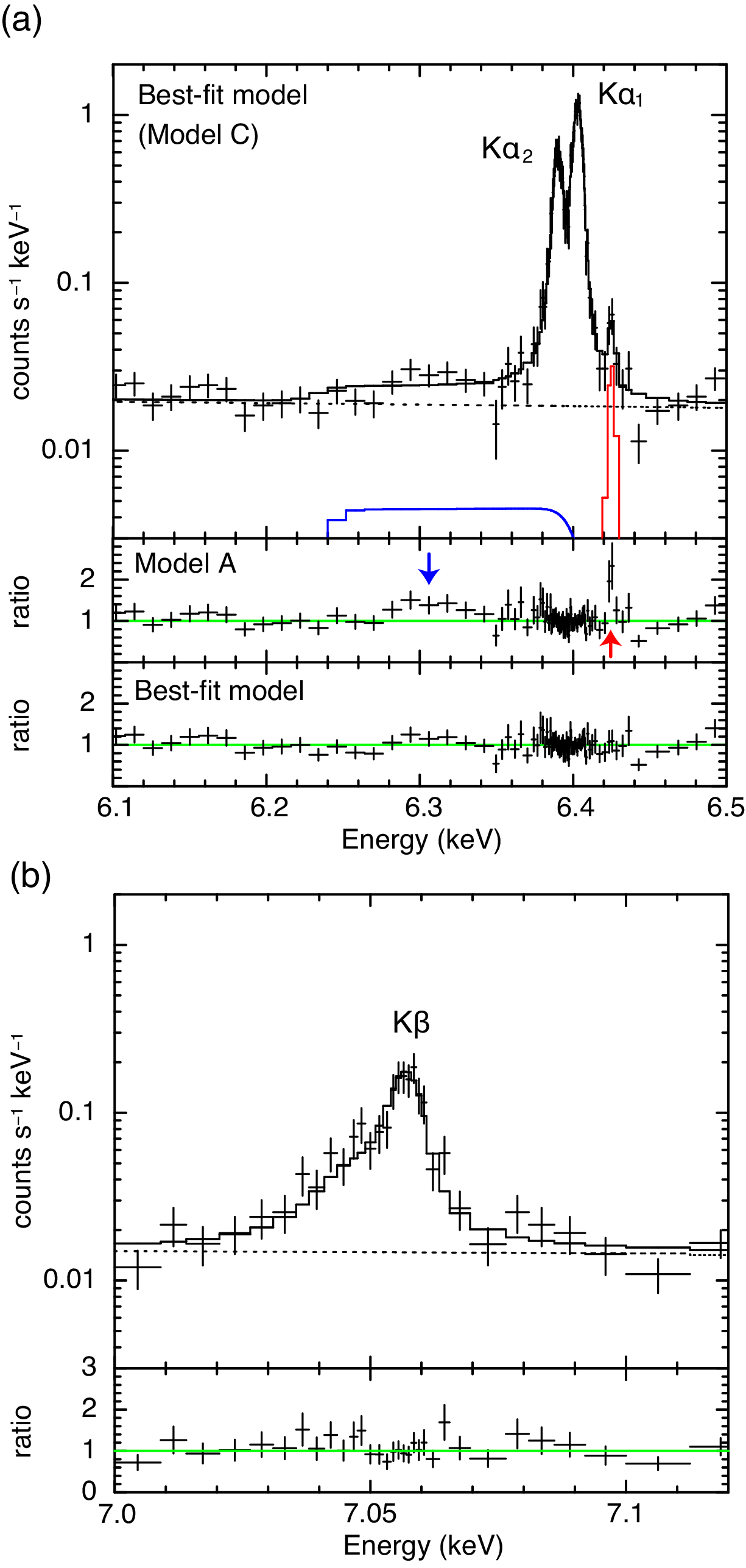}
\caption{(a) Merged XRISM/Resolve spectrum  from two observations of the GCR in the Fe K$\alpha$-complex band. Top:  Observed spectra with the best-fit model (Model~C; solid line). The dashed line is the absorbed power-law continuum component. Blue and red  lines show the model components representing the excess  in the tail part and the unidentified line, respectively.  Middle: Residuals to Model~A (see text). Blue and red arrows point to  the excess continuum  and line-like residuals, respectively. Bottom: Residuals to Model~C.
(b) Same as (a), but for the Fe K$\beta$-complex band with (top)  the observed spectrum with Model~C and (bottom) residuals.
}
\end{center}
\end{figure}

We modeled the neutral-Fe-line spectrum in the 5--8~keV band with a phenomenological model consisting of a power-law continuum and line features, both subject to  interstellar absorption within the MC and along the line of sight to the GCR  with an assumed  total hydrogen column density  of $N_{\rm H}=18.8\times10^{22}$~cm$^{-2}$  based on the estimate by \citet{Nobukawa10}. For the line features, we adopted the laboratory-based empirical model  formulated by \citet{Holzer97}, in which the Fe K$\alpha$ and K$\beta$ complexes are  parameterized by seven and four components, respectively. Unlike the original model by \citet{Holzer97}, the lines from  an MC in the GCR are likely  broadened  by velocity dispersion  within the MC. We incorporated this effect by replacing the intrinsic Lorentzian profile of each component in the original model with a Voigt function, which  convolves each Lorentzian with a Gaussian of a common width $\sigma$. We first allowed the overall energies of the K$\alpha$ and K$\beta$ complexes to vary independently, while fixing the relative energies of the Voigt components within each complex to the laboratory values.
 Model-fitting yielded best-fit line energies of   $6403.6\pm0.2$~eV and $7057.9\pm0.6$~eV for the dominant K$\alpha$ and K$\beta$ components, respectively,  corresponding to an energy separation of $654.3\pm0.6$~eV. This energy separation agrees within  uncertainties with the laboratory value of $654.21$~eV \cite{Holzer97}, consistent with the emission  originating from neutral  iron. In contrast, the absolute line energies are systematically shifted towards the lower energy by $\sim0.5$~eV  relative to the respective laboratory values of $6404.148$~eV and $7058.36$~eV, corresponding to a Doppler velocity of a few tens of km~s$^{-1}$.  Since this  falls well within the range of the expected  bulk velocity range for a MC in the GCR \cite{Tokuyama2019}, we applied a common Doppler velocity to all lines in the following analyses to represent the cloud's bulk line-of-sight motion, with the rest-frame line energies fixed to the values  presented in \citet{Holzer97}.

This initial  model (Model~A) reproduces the overall shapes of the K$\alpha$ and K$\beta$ complexes. However,  an unidentified line-like  residual remains on the high-energy side of K$\alpha$ (red arrow in Fig.~1). To  evaluate its statistical significance, we refitted the spectrum, adding to Model A  a single Voigt component with free parameters for centroid, Lorentzian FWHM, Gaussian width, and normalization (Model~B), to which no bulk-velocity shift was applied.  
The centroid energy  was determined to be $6425.1\pm1.0$~eV, with a Lorentzian FWHM of $<2.5$~eV, a velocity broadening of $<107$~km~s$^{-1}$, and a flux of $(4.8\pm2.4)\times10^{-6}$~ph~s$^{-1}$~cm$^{-2}$. The detection significance  was 3.2$\sigma$ based on the $\chi^2$ fit.
We also analyzed the February and August 2024 spectra separately and  confirmed the feature in both at $>2\sigma$ levels, with centroids of $6424.2\pm2.3$ eV and $6425.6\pm1.5$~eV, and  fluxes of $(4.6\pm3.3)\times10^{-6}$ and $(4.9\pm3.8)\times10^{-6}$~ph~s$^{-1}$~cm$^{-2}$, respectively. 
%$6424.8\pm2.3$ eV and $6426.2\pm1.5$~eV, 

A broad excess feature also remains on the low-energy side of K$\alpha_2$ (blue arrow in Fig. 1), which may be attributed to the Compton shoulder of Fe K$\alpha$ (cf. \cite{Watanabe03}).
We modeled this excess component phenomenologically  with  overlapping Gaussians  between 6.24 and 6.40~keV and added  them to Model~B, referring to it as  Model~C. Details of the Compton-shoulder model and its statistical evaluation are provided in  Supplemental Material \citep{Supplement}. 
Model C improves the fit relative to Model B ($\chi^2/$d.o.f. $= 287.0/283$ compared with
301.5/284), with an $F$-test probability $1.0\times10^{-4}$ ($F$-value $= 14.2$).  Table~I lists the best-fit parameters, and   Fig.~1 displays the model and residuals.    In the following discussion, we quote the parameter values from the $\chi^2$ fitting.  

\begin{table*}[ht]
\caption{Best-fit parameters.}\label{tab:LTsample}
  \centering
  \begin{ruledtabular}
  \begin{tabular}{llcc}
     \noalign{\vskip3pt}  Component & Parameter & chi-square & C statistics \\  
      \hline\noalign{\vskip3pt} 
    $v_{\rm LSR}$ (km~s$^{-1}$)\footnotemark[1]  &  &  $37.7\pm7.2$ & $37.6\pm6.9$ \\
    Velocity broadening $\sigma$ (km~s$^{-1}$)  &  &  $31\pm25$ & $39\pm22$ \\
    Fe K$\alpha_1$  &  Flux\footnotemark[2] & $254.0\pm12.5$ & $257.9\pm12.6$ \\   
   Fe K$\alpha_2$  &    Flux\footnotemark[2] & $129.4\pm9.5$ & $131.6\pm9.6$ \\   
   Fe K$\beta$  &  Flux\footnotemark[2] & $55.8\pm6.3$ & $57.8\pm6.5$ \\   
   Compton shoulder & Flux\footnotemark[2] & $20.4\pm8.6$ & $21.0\pm8.8$ \\   
\hline\noalign{\vskip3pt}
   Unidentified line & Center energy (eV) & $6425.1\pm1.0$ & $6425.0\pm1.0$ \\  
   %$6425.6\pm1.2$ & $6425.7\pm1.3$ \\
                & Lorentzian FWHM (eV) & $<2.5$ & $<2.6$ \\  
                & Velocity broadening (km~s$^{-1}$)  & $<107$ & $<103$ \\  
                & Flux\footnotemark[2] & $4.8\pm2.4$ & $4.7\pm2.4$ \\   
\hline\noalign{\vskip3pt} 
     & & $\chi^2$/d.o.f. = 287.0/283 & C-stat/d.o.f. = 279.7/283 \\   
\end{tabular}
\end{ruledtabular}
 \footnotetext[1]{Redshift velocity with respect to the local
standard of rest (LSR).}
 \footnotetext[2]{Absorption-corrected flux in  $10^{-6}$~photon~s$^{-1}$~cm$^{-2}$.} 
% \footnotetext[3]{Absorption-corrected line flux  (the sum of the  Gaussian functions) in  $10^{-6}$~photon~s$^{-1}$~cm$^{-2}$.} 
% \footnotetext[4]{Absorption-corrected line flux in  $10^{-6}$~photon~s$^{-1}$~cm$^{-2}$.} 
\end{table*}

\paragraph*{Discussion.---}
 Using XRISM/Resolve, we acquired high-resolution spectra of the Fe K$\alpha$ and K$\beta$ complexes from the GCR, which are arguably the highest-quality X-ray spectra of the Fe K lines from cosmic objects. The Fe K$\alpha$–K$\beta$ energy separation supports  a neutral  iron origin.
%We obtained the asymmetric profiles of the Fe K$\alpha$ and K$\beta$ complexes, which could not be resolved in previous X-ray CCD observations.
The  empirical model derived from laboratory measurements \cite{Holzer97}  reproduces the observed line complex remarkably well, which unequivocally supports the interpretation of the origin.  Conversely, this result is the highest-quality astrophysical  validation of the laboratory-based atomic model. 

These high-resolution spectra also enable us to constrain  the kinematics quantitatively through Doppler-shift measurements. 
We converted the measured line-of-sight velocity to the Local Standard of Rest (LSR) frame by accounting for the Sun’s peculiar motion relative to the LSR \cite{Schoenrich10}, obtaining  $v_{\rm LSR}=37.7 \pm 7.2$~km~s$^{-1}$ (Table~I).
The Doppler broadening is $\sigma_v = 31 \pm 25$ km s$^{-1}$. 
Both the bulk velocity and velocity dispersion are consistent with radio  measurements of the  kinematics of the cloud at $(l, b) \sim (0.1^\circ, -0.1^\circ)$ and that of the general population of MCs toward the GCR \cite{Tokuyama2019}. 
This consistency  in these kinematic properties  independently confirms  that the neutral Fe  emission originates in the GCR MCs.

%Ka3,4 
The unidentified line-like feature  at $6425.1\pm1.0$~eV was detected at  3.2$\sigma$ significance. 
We  evaluate  five potential scenarios for its  origin: (1) Mn XXV Ly$\alpha_2$ ($\sim6424$~eV) from the high-temperature plasma responsible for the Fe XXV He$\alpha$ emission observed in the GCR (cf. \cite{Koyama96, Koyama18}), (2) Doppler-shifted neutral Fe K$\alpha$ complex from a high-velocity component  in the MC, (3) Fe XVI K$\alpha_1$ ($\sim6426$~eV) emission produced by de-excitation of Na-like iron ions formed through photoionization of Mg-like iron by intense X-rays from Sgr A$^*$, (4) the Fe K$\alpha_{3,4}$ satellite complex associated with the neutral Fe K$\alpha$ emission, and (5) a previously unseen satellite spectrum altered due to   specific physical and/or chemical  states of  iron distinct from  standard solid-metal   laboratory settings. 

Scenario (1) is highly unlikely because Mn XXV Ly$\alpha_1$, expected to be  approximately twice as intense as Ly$\alpha_2$, is not  observed. 
A previous study obtained the Mn~XXV~Ly$\alpha$/Mn~XXIV~He$\alpha$ intensity ratio to be 0.28 \cite{Nobukawa10}. Applying this ratio to the Resolve upper limit  for the Mn XXIV He$\alpha$  flux, $<4.2\times10^{-6}$~ph~s$^{-1}$~cm$^{-2}$, yields an expected  Mn~XXV~Ly$\alpha$  flux of $<1.2\times10^{-6}$~ph~s$^{-1}$~cm$^{-2}$, well below the observed flux of the unidentified line  of $(4.8\pm2.4)\times10^{-6}$~ph~s$^{-1}$~ cm$^{-2}$.
%Finally, the Doppler shift measured for Fe He$\alpha$ ($\sim3$~eV) should also apply to Mn Ly$\alpha$. Correcting for this shift moves the rest-frame centroid of the unidentified feature farther from the literature value of Mn XXV Ly$\alpha_2$. 

Scenario (2) is similarly implausible.  Explaining the energy shift of $\sim21$~eV relative to   the rest-frame centroid  of neutral Fe K$\alpha$ (6404~eV) with Doppler motion  would require $v_{\rm LSR}$  $\sim990$~km~s$^{-1}$, which   far  exceeds the  observed $v_{\rm LSR}$  range of  GCR MCs,   $-200$ to $+200$~km~s$^{-1}$ \cite{Tokuyama2019}.
%Although small high-velocity compact clouds with unusually broad molecular-line profiles have been discovered in the GC \cite{Takekawa17}, their velocity widths of $\Delta v\gtrsim40$~km~s$^{-1}$ are still far too small to account for the required shift.

Scenario (3) considers the possibility that  a portion of the MC is photoionized rather than neutral. Assuming that the source of the unidentified line shares the  bulk motion  of the neutral Fe lines, its rest-frame centroid energy is $6425.7\pm1.0$~eV, consistent with the Fe XVI K$\alpha_1$ line produced by the photoionization of Mg-like iron. 
   However, testing this within the standard X-ray reflection nebula  model, in which a flare from Sgr A$^*$ with a luminosity of $L\sim 10^{39}$~erg~s$^{-1}$ irradiates  an MC with a density of $n = 10^{3}$--$10^{4}$~cm$^{-3}$ at
the projected distance between the observed region and Sgr A$^*$  of $R\sim$25~pc, yields  a photoionization parameter $\xi = L/(nR^2)$  on the order of $10^{-5}$--$10^{-4}$~erg~cm~s$^{-1}$.  Photoionization calculations with XSTAR \cite{Kallman04} indicate that  iron  is at most singly ionized at such low  $\xi$,  ruling out significant populations of Mg-like  iron.
Scenario (3) is therefore rejected.

For scenario (4), we refer to the K$\alpha_{3,4}$ satellite spectrum derived from the Resolve ground-test data, along with the primary Fe K$\alpha$ emission, both   from a metallic  iron target irradiated with X-rays from an X-ray tube (see  Supplemental Material \cite{Supplement} for details of the experiment). 
The determined centroid energy of the K$\alpha_{3,4}$ complex was $6433.6 \pm 0.9$~eV (Fig.~2),  
corresponding to an offset of $34.8 \pm 0.9$~eV from the K$\alpha_{1,2}$ centroid. 
The systematic uncertainty due to the dependence of the complex centroid on the incident photon energy is estimated to be $\sim0.5$~eV \cite{Diamant2006}.
This ground-test result is consistent with previous laboratory measurements, where the centroid energy oﬀset lies in the range of 30--40 eV \cite{Parratt36, Diamant2006}.
%When this result is compared with other measurements, we must account for the dependence of the complex centroid on  incident photon energy. 
%Based on the results of \citet{Diamant2006}, the systematic uncertainty associated with this effect in the Resolve ground-test measurement is estimated to be $\sim0.5$~eV.
%This effect is smaller than the statistical uncertainty of our centroid measurement and therefore does not affect the comparisons below.
%laboratory measurements of the Fe K$\alpha_{3,4}$ satellite complex are available. 
%Previous studies have found the centroids of  the K$\alpha_{3,4}$ complex lie 30--40~eV above that of the K$\alpha_{1,2}$ complex (see the references in \cite{Diamant2006}); in particular, Parratt \cite{Parratt36} measured a centroid separation of 33.4~eV.
%The ground-test result is thus consistent with the previous laboratory measurements. 
In contrast, the unidentified line in the GCR spectrum is $7.9\pm1.3$~eV below the K$\alpha_{3,4}$ centroid measured in the ground test. This discrepancy in the centroid energy cannot be  explained by the measurement uncertainties of $\pm0.9$ and $\pm0.5$~eV.
%although its Lorentzian FWHM upper limit of $<2.4$~eV does not conflict with the ground-test value of $3.6\pm1.8$~eV.
 
To further test scenario (4), we evaluate the intensity of the K$\alpha_{3,4}$ satellite complex
   at its conventional energy of $\sim6434$~eV in our observed spectrum. If the observed spectrum shows the K$\alpha_{3,4}$ complex within the expected intensity range, it will confirm the overall consistency between the obtained spectrum and the ground-test result and further support the rejection of scenario (4). 
We add a Voigt component to Model~C, fixing its centroid energy and Lorentzian width to the ground-test values, its Gaussian width and its bulk-motion velocity to the respective best-fit values of the neutral Fe lines. 
The fit yields an upper limit of 0.60\% for the K$\alpha_{3,4}/K\alpha_{1,2}$ flux ratio, 
consistent with the expected value of $\sim$0.4\% for a photon index of $\Gamma \sim 2$ (\cite{Terrier2010, Shigeoka04, Thomas1984}; see  Supplemental Material \cite{Supplement}). This confirms that the feature at $\sim6425$~eV is distinct from the primary K$\alpha_{3,4}$ satellite at $\sim6434$~eV.
%on the integrated intensity of the K$\alpha_{3,4}$ complex relative to the total K$\alpha_{1,2}$ intensity. 
%The corresponding ratio in the ground-test data was $0.40 \pm 0.08$\%. 
%Because this ratio depends on the incident X-ray energy, the difference between the incident spectra in the GC and the ground test should be considered. Assuming a photon index of $\sim 2$ for the incident X-ray spectrum illuminating the MC \cite{Terrier2010} and an effective photon index of 1.4--1.5 for the X-ray-tube bremsstrahlung, the K$\alpha_{3,4}$/K$\alpha_{1,2}$ intensity ratio in the GC is expected to be lower than the ground-test value by $\sim 10\%$ \cite{Shigeoka04,Thomas1984}. After accounting for this difference, the upper limit obtained from the GC spectrum is consistent with the ratio measured in the ground test. Therefore, the presence of the K$\alpha_{3,4}$ complex at its conventional energy of $\sim6434$~eV is not excluded, leaving open the possibility that the unidentified line at $\sim6425$~eV is a distinct spectral feature.

 In consequence, scenario (5) remains  the only possible interpretation among the five scenarios. For example, the Fe K$\alpha_{3,4}$ satellite profile  might be highly modified if the emitting  iron is  bound within specific chemical compounds in the MC.    Although the fact that reported changes in the K$\alpha_{3,4}$ satellite energies relative to the primary K$\alpha$  lines for other lighter elements are generally small ($\lesssim1$~eV) \cite{Murti2008, Fazinic2023, Sanchez2019} seems to suggest the observed energy shift by 8~eV (from 6433.6~eV to 6425.7~eV) to be rather unlikely, our knowledge about iron satellite lines in various chemical and physical states 
 %other than solid metal 
 is highly limited. Relativistic multi-configurational Dirac–Fock calculations predict  Fe K$\alpha_{3,4}$ transitions near 6425~eV and those extending below 6420~eV,  though weaker than the dominant component  at $\sim$6435~eV \citep{Diamant2006} discussed above.   Iron in  different chemical states from solid metal  might alter the relative  branching ratios of these transitions and thereby modify the apparent satellite profile sufficiently to produce the observed feature.      

Thus, the origin of the  $\sim6425$~eV line remains an open question. 

\begin{figure}[ht]   
  \centering
  \includegraphics[width=75mm]{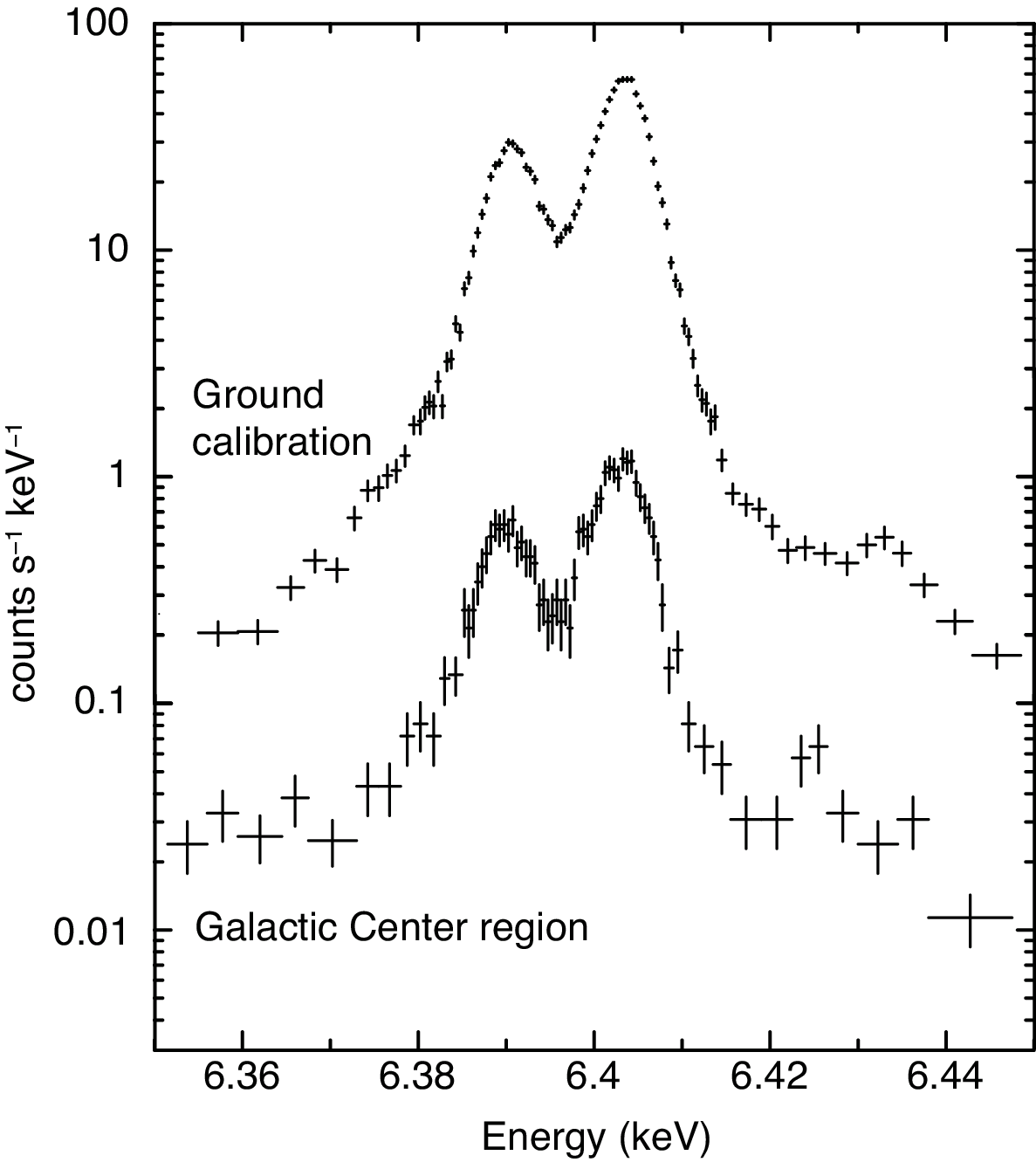}
  \caption{Comparison of XRISM/Resolve Fe K$\alpha$ spectra obtained in the ground calibration and in  our observations of the GCR.}
  \label{fig:wide}
\end{figure}

\paragraph{Conclusion and Future Prospects.---}
 Using XRISM/Resolve, we conducted high-resolution spectroscopy of the neutral Fe K-shell lines from MCs toward the GCR.  An empirical model based on laboratory measurements well described the Fe K$\alpha$ and K$\beta$ complexes.    
%We detected an excess on the low-energy side of the K$\alpha_{1,2}$ complex at 3.9$\sigma$ level, which may be attributed to Compton scattering. This feature was reproduced by the simple simulation in which a spherical MC is illuminated by an external X-ray source.
On the high-energy side of Fe K$\alpha$, however, we detected an unidentified line at $\sim6425$~eV at 3.2$\sigma$ significance.  The centroid energy is distinctly lower than  that of the K$\alpha_{3,4}$ complex ($\sim6434$~eV) measured in laboratory experiments and the Resolve ground-calibration test.    The origin of the unidentified line at $\sim6425$~eV remains an open question.  Although the  K-shell satellite emission  from iron in  some specific chemical or physical state  may possibly accounts for the line,   the currently available laboratory data cannot provide a definitive answer. This  highlights  current limitations in our understanding of Fe K-shell satellite emission  and  also the need for systematic laboratory studies under a wider range of physical and chemical conditions.  This discovery was likely possible because we used data from a natural laboratory in the Universe rather than artificial laboratory settings.  In this sense, astrophysical observations with unprecedentedly high-precision X-ray spectroscopy with XRISM, and then NewAthena in the near future, promise to continue bringing unexpected discoveries at the intersection of astrophysics and fundamental atomic and condensed-matter physics.

% If you have acknowledgments, this puts in the proper section head.
\begin{acknowledgments}
\paragraph{Acknowledgments.---}
We are deeply grateful to the entire XRISM team for their dedication to the construction, launch, calibration, and operation of this observatory.
The authors  thank Prof. Takeshi Mukoyama, Prof. Jun Kawai, Dr. Shuo Zhang, and Dr. Stephen DiKerby for their expert insights, which significantly improved the quality of this study. 

This work was supported in part by the U.S.\ Department of Energy
through Lawrence Livermore National Laboratory under Contract
No.~DE-AC52-07NA27344. NASA support was provided under Contracts
Nos.~80GSFC21M0002 and 80GSFC24M0006 and Grants
Nos.~80NSSC20K0733, 80NSSC18K0978, 80NSSC20K0883,
80NSSC20K0737, 80NSSC24K0678, 80NSSC18K1684,
80NSSC23K0650, and 80NSSC22K1922.
Additional support was provided by JSPS KAKENHI Grants
Nos.~JP22H00158, JP22H01268, JP22K03624,
JP23H04899, JP21K13963, JP24K00638, JP24K17105,
JP21K13958, JP21H01095, JP23K20850, JP24H00253,
JP21K03615, JP24K00677, JP20K14491, JP23H00151,
JP19K21884, JP20H01947, JP20KK0071, JP23K20239,
JP24K00672, JP24K17104, JP23H00121, JP19K14762, JP23K03459, JP24K17093, JP20K04009,
JP21H04493, JP25K23398, JP26K00741, JP20H01946, JP23K13154, and
JP20H05857; the JSPS
Core-to-Core Program under Grant No.~JPJSCCA20220002; and
the Strategic Research Center of Saitama University.
F.M.\ acknowledges financial support from the Centre national
d'\'etudes spatiales (CNES), France
(ROR: \url{https://ror.org/04h1h0y33}), within the framework of
the XRISM mission. E.B.\ acknowledges support from the Israel
Science Foundation under Grant No.~2617/25. L.C.\ acknowledges
support from NSF Award No.~2205918. C.D.\ acknowledges support
from STFC under Grant No.~ST/T000244/1. L.G.\ acknowledges
support from Canadian Space Agency Grant No.~18XARMSTMA.
N.O.\ acknowledges partial support from the Organization for the
Promotion of Gender Equality at Nara Women's University.
M.S.\ acknowledges support from the RIKEN Pioneering Project
``Evolution of Matter in the Universe'' (r-EMU) and the Rikkyo
University Special Fund for Research (Rikkyo SFR). A.T.\
acknowledges support from the Kagoshima University postdoctoral
research program (KU-DREAM). 
S.U.\ acknowledges support from the Program for Forming Japan’s Peak Research Universities (J-PEAKS) Grant Number JPJS00420230006.
S.Y.\ acknowledges support from the RIKEN SPDR Program.
I.Z.\ acknowledges partial support from the Alfred P.\ Sloan
Foundation through a Sloan Research Fellowship. 
This work was also supported by JST SPRING, Grant Numbers JPMJSP2182 and JPMJSP2115. 
\end{acknowledgments}

\paragraph{Data availability.---}The XRISM/Resolve Galactic Center data analyzed in this work are  publicly available at XRISM Archive \cite{Data}.

% Create the reference section using BibTeX:
\bibliography{apssamp}\sloppy
% Specify following sections are appendices. Use \appendix* if there
% only one appendix.

\end{document}